\pdfoutput=1
\documentclass[12pt]{article}

\usepackage{amsmath,amssymb,amsthm,mathtools,mathrsfs,dsfont,bm}
\usepackage{graphicx,color,xcolor}
\usepackage{enumerate}
\usepackage{xurl}

\usepackage{booktabs}
\usepackage{multirow}
\usepackage{array}
\usepackage{arydshln}
\usepackage{booktabs}
\usepackage{pdflscape}  %
\usepackage{rotating}
\usepackage{graphicx}
\usepackage{subcaption}
\usepackage{float}
\usepackage[font=small]{caption}

\usepackage[ruled]{algorithm2e}
\usepackage{algorithmic}

\usepackage{natbib}

\usepackage{hyperref}
\hypersetup{
    colorlinks=true,
    linkcolor=blue,
    citecolor=blue,
    filecolor=magenta,
    urlcolor=cyan,
}

\usepackage{footmisc}
\usepackage[section]{placeins}
\usepackage{setspace}

\newtheorem{theorem}{Theorem}

\newtheorem{proposition}{Proposition}
\newtheorem{corollary}{Corollary}

\newtheorem{example}{Example}

\DeclareMathOperator*{\argmax}{arg\,max}

\newcommand{\x}{\boldsymbol{x}}
\newcommand{\X}{\mathbf{X}}

\newcommand{\M}{\mathbf{M}}

\newcommand{\F}{\mathbf{F}}
\newcommand{\y}{\boldsymbol{y}}

\newcommand{\blind}{0}

\begin{document}

\def\spacingset#1{\renewcommand{\baselinestretch}%
{#1}\small\normalsize} \spacingset{1}

\if0\blind
{
  \title{\bf {Factor-augmented hurdle Poisson model for high-dimensional count data}}
  \author{Zhijing Wang$^{1}$, Peirong Xu$^{2}$, and Tao Wang$^{3\ast}$\\[2ex]
  \parbox{0.95\textwidth}{\centering\small
  $^{1}$School of Statistics, Beijing Normal University, Beijing 100875, China\\
  $^{2}$School of Mathematical Sciences, Shanghai Jiao Tong University, Shanghai 200240, China\\
  $^{3}$School of Mathematical Sciences, Institute of Natural Sciences, MOE-LSC, CMA-Shanghai, Shanghai Jiao Tong University, Shanghai 200240, China\\[2ex]
  $^{\ast}$E-mail: neowangtao@sjtu.edu.cn}}
  \date{}
  \maketitle
}  \fi

\bigskip
\begin{abstract}
Zero-inflated count data are prevalent in many fields, particularly in biology and text analysis. Dimension reduction for high-dimensional count data in the presence of excess zeros and dependencies among count variables remains challenging. In this paper, we propose a factor-augmented hurdle Poisson (FAHP) model that integrates factor modeling and inverse regression for sufficient dimension reduction. The count vector is decomposed into a binary indicator vector and a shifted count vector, allowing us to identify reduction directions from both components. Latent factors are introduced to capture residual dependencies among count variables and accommodate overdispersion. The two components are linked through shared latent factors without imposing a restrictive functional relationship between them. We establish the sufficient dimension reduction property of the model, which enables prediction based on low-dimensional scores. We develop a projected alternating maximization algorithm for parameter estimation and establish finite-sample error bounds and optimal convergence rates for the estimators of the natural parameter matrices. We also propose an information criterion for selecting the number of factors and establish its model selection consistency. \textcolor{black}{Extensive simulation studies and two real data applications demonstrate the effectiveness of FAHP compared to competing methods.}
\end{abstract}

\noindent%
\vfill

\newpage
\spacingset{1.9} %

\section{Introduction}

Multivariate count data, increasingly collected owing to technological advancements, are particularly prevalent in the life sciences and social sciences. Examples include microbial read count data generated by sequencing technologies and word count data derived from textual documents \citep{gentzkow2010drives, wang2018gene,  grimmer2022text}. Two common characteristics of these data are high dimensionality and sparsity. First, advances in next-generation sequencing technologies and the proliferation of digital media have substantially increased the number of features that can be measured or extracted. Second, the resulting count vectors often contain a large proportion of zeros, and the presence or absence of individual features may itself carry information. Motivated by these characteristics, we develop a statistical learning method that explicitly accounts for data sparsity while exploiting the information available in high-dimensional count data.

Let ${Y}$ denote the response variable of interest and $\boldsymbol{X}$ the count vector. A natural approach to investigating their relationship or predicting ${Y}$ from $\boldsymbol{X}$ is to model the conditional expectation $\mathbb{E}({Y} \mid \boldsymbol{X})$. However, the high dimensionality of $\boldsymbol{X}$ renders ordinary least squares and other standard techniques infeasible. A common practice is to transform the count data and fit regularized regression models. Typical transformations include normalization by the total count, logarithmic transformations, and the centered log ratio transformation (CLR). However, logarithmic and CLR transformations require special treatment of zeros, which may introduce bias \citep{silva2006log,shi2022high,chen2024logs}. Following these transformations, important features are often identified by minimizing a penalized loss function, commonly with an $L_1$ penalty \citep[see][and references therein]{hastie2015statistical}. However, sparsity of the count vector does not necessarily imply sparsity of the regression coefficients, and the latter assumption may not always be appropriate \citep{cook2012estimating}.

The forward regression strategy treats the count vector as a high-dimensional predictor without explicitly modeling its distribution. An alternative is to employ a generative model for the count vector, which can facilitate the characterization of associations between the response and predictors while accounting for dependencies among predictors. In the absence of response information, factor models provide a natural framework for capturing the underlying low-dimensional structure of multivariate count data. For example, topic models, such as latent Dirichlet allocation, characterize count vectors through multinomial distributions with a low-dimensional structure imposed on the multinomial probabilities \citep{blei2003latent, blei2012probabilistic}. Another class of models directly characterizes count data through Poisson factor models \citep{jentsch2021poisson,liu2023generalized}. To accommodate zero inflation, \citet{sohn2018glm} consider fixed zero-inflation probabilities, while \citet{xu2021zero} relate the zero-inflation probabilities to the Poisson parameters through a logistic link. These restrictions on the zero-inflation mechanism may limit model flexibility.

When the response information is available, a supervised generative approach is to model the conditional distribution of $\boldsymbol{X}$ given ${Y}$ through inverse regression \citep{li2018sufficient}. Building upon the seminal works of sliced inverse regression \citep{li1991sliced} and sliced average variance estimation \citep{cook1991sliced}, inverse regression has become a popular approach to sufficient dimension reduction (SDR), which aims to obtain low-dimensional representations of the predictors that preserve all information relevant to the response \citep[see][and references therein]{huang2022review}. For multivariate count data, multinomial logistic regression provides a natural modeling framework, leading to the development of multinomial inverse regression (MNIR) \citep{taddy2013multinomial}. However, fitting multinomial regression can be computationally intensive in high-dimensional settings, motivating the use of Poisson regression as a computationally efficient alternative \citep{taddy2015distributed}. Neither approach explicitly accounts for the sparsity of count data. To address this issue, \citet{kelly2021text} introduced a hurdle distributed multinomial regression (HDMR) model for text selection, in which the first component models the inclusion of individual words, and the second component models their positive counts using a shifted Poisson distribution.

These inverse regression methods achieve SDR by projecting the count data onto directions determined by the regression coefficients associated with the response. While MNIR operates directly on the count vector, HDMR decomposes the count vector into an extensive margin (an indicator vector) and an intensive margin (a shifted count vector) and performs dimension reduction separately for the two components. However, these methods do not explicitly account for residual dependencies among predictors after conditioning on the response. Such dependencies are particularly common in high-dimensional settings. A natural approach to capturing these residual dependencies is to incorporate latent factors into the regression models \citep{fan2020factor, fan2023latent, pang2023factor}. In this paper, we propose a factor-augmented hurdle Poisson (FAHP) model that incorporates latent factors into both the binary and positive count components of the hurdle model. The introduction of latent factors allows FAHP to capture residual dependencies among predictors and accommodate overdispersion. Moreover, by sharing latent factors across the two components, FAHP captures common sources of variation underlying the presence and intensity of counts without imposing a restrictive functional relationship between the two components.

\begingroup\emergencystretch=2em\relax
Similar to existing model-based inverse regression methods, FAHP aims to identify low-dimensional representations of the predictors that preserve all information relevant to the response. A distinctive feature of FAHP is that the loading vectors associated with the latent factors, in addition to the regression coefficient vectors associated with the response, provide directions for sufficient dimension reduction. Unlike variable selection methods, which retain a subset of the original predictors, FAHP seeks low-dimensional subspaces that summarize the information relevant to the response. By incorporating response information into factor modeling, FAHP provides a supervised dimension reduction framework for high-dimensional sparse count data.
\par\endgroup

In many studies in the social and biological sciences, dimension reduction is not an end in itself but serves as a basis for subsequent predictive analyses \citep{gentzkow2019text,kidzinski2022generalized, zhang2022joint}. Under FAHP, prediction can be performed using the low-dimensional scores obtained from the estimated reduction subspaces. For parameter estimation, we develop a projected alternating maximization algorithm that optimizes the joint likelihood over a constrained parameter space. We establish finite-sample error bounds and optimal convergence rates for the estimators of the natural parameter matrices, as well as convergence rates for the estimated latent factors, loading matrices, and regression coefficient matrices. Moreover, given the importance of determining the number of factors in factor models \citep{bai2002determining, lam2011estimation}, we propose an information criterion and establish its model selection consistency. To the best of our knowledge, this is the first study to investigate both the theoretical and computational aspects of joint modeling for zero-inflated count data within the SDR framework.

The remainder of this article is organized as follows. In Section~\ref{sec-model}, we introduce the FAHP model and establish its SDR property. In Section~\ref{sec-para}, we develop a projected alternating maximization algorithm for parameter estimation and propose an information criterion for determining the number of factors. In Section~\ref{thm}, we establish the theoretical properties of the proposed method. In Section~\ref{sec-simu}, we evaluate the performance of FAHP through simulation studies. In Section~\ref{real}, we present two real data applications. Section~\ref{sec-dis} concludes with a brief discussion. Additional numerical studies and technical proofs are provided in the Supplementary Materials.

\section{Factor-augmented hurdle Poisson model}\label{sec-model}

Rather than directly modeling the conditional distribution of $Y$ given the $p$-dimensional count vector $\boldsymbol{X} = (X_1, \ldots, X_p)^\top$, we adopt an inverse regression approach that models the conditional distribution of $\boldsymbol{X}$ given $Y$.

Our starting point is the multinomial distribution. Let $\boldsymbol{x} = (x_1, \ldots, x_p)^\top$ and $y$ be realizations of $\boldsymbol{X}$ and $Y$, respectively.   Define $M = \sum_{j=1}^p X_j$ and $m = \sum_{j=1}^p x_j$. Conditional on $M = m$ and $Y = y$,  the probability mass function of $\boldsymbol{X} = \boldsymbol{x}$ is given by 
\begin{equation}\label{1117e1}
    f_{\rm MN}(\boldsymbol{x}; m, \boldsymbol{\pi}) = \frac{m!}{x_1! x_2! \cdots x_p!} \prod_{j=1}^p \pi_j^{x_j},
\end{equation}
where $\boldsymbol{\pi} = (\pi_1, \ldots, \pi_p)^\top$ is the vector of probabilities satisfying $\pi_j >0$ for $j =1, \ldots ,p$ and $\sum_{j=1}^p \pi_j = 1$. Multinomial logistic regression models the dependence of $\boldsymbol{\pi}$ on $y$ as
\begin{equation}\label{1117e2}
    \pi_j = \frac{\exp(\alpha_j + \boldsymbol{\gamma}_j^\top \boldsymbol{s}_{{y}})}{\sum_{k=1}^p \exp(\alpha_k + \boldsymbol{\gamma}_k^\top \boldsymbol{s}_{{y}})},
\end{equation}
where \( \alpha_j \) is the intercept,  \( \boldsymbol{s}_{{y}} \) is a $d$-dimensional vector of basis functions evaluated at ${{y}}$, and \( \boldsymbol{\gamma}_j \) is the corresponding regression coefficient vector.

Multinomial logistic regression also provides a natural framework for dimension reduction in the forward regression of $Y$ on $\boldsymbol{X}$. Let $\mathbf{\Gamma} = \left(\boldsymbol{\gamma}_1, \ldots, \boldsymbol{\gamma}_p \right)^{\top}$. Then, under the model specified by \eqref{1117e1} and \eqref{1117e2}, ${{Y}}$ is independent of ${\boldsymbol{X}}$ given $\mathbf{\Gamma}^{\top} {\boldsymbol{X}}$ and $M$, denoted by ${{Y}} \perp \!\!\! \perp {\boldsymbol{X}} \mid \left\{\mathbf{\Gamma}^{\top} {\boldsymbol{X}}, M \right\}$. \citet{taddy2013multinomial} referred to this model as multinomial inverse regression (MNIR).

Despite its popularity, multinomial regression has two limitations. First, for high-dimensional count data, maximum likelihood estimation can be computationally intensive because the normalization term in \eqref{1117e2} couples the regression parameters across count variables. Second, the multinomial distribution does not explicitly model the occurrence of zeros separately from the magnitude of positive counts, limiting its flexibility when the presence or absence of individual features is itself of interest. To address the computational challenge, \citet{taddy2015distributed} proposed a distributed multinomial regression (DMR) approach that approximates multinomial regression using independent Poisson regressions. Specifically, conditional on $y$ and the offset $\log (m)$, the $X_j$ are assumed to be independent Poisson variables with log means $\log (m) + \alpha_j  + \boldsymbol{\gamma}_j^\top \boldsymbol{s}_{y}$. These Poisson regressions can be fitted in parallel. To accommodate sparse count data, \citet{kelly2021text} extended this approach by replacing each Poisson regression with a hurdle Poisson regression consisting of two components: a logistic regression for $\mathbf{1}\left(X_{j} > 0\right)$, and a Poisson regression for $X_j-1$ conditional on $X_j >0$. The resulting model is referred to as hurdle distributed multinomial regression (HDMR). Like MNIR, both DMR and HDMR provide model-based approaches to dimension reduction in the forward regression of $Y$ on $\boldsymbol{X}$.

These inverse regression models discussed thus far impose restrictive assumptions on the dependence structure among count variables conditional on $Y$. Consequently, they may fail to adequately capture complex residual dependencies among count variables. To account for such dependencies, \citet{pang2023factor} proposed a probabilistic multinomial regression model that augments the response-related basis functions with latent factors. Notably, the loading vectors associated with these latent factors provide additional directions for dimension reduction in the forward regression of $Y$ onto $\boldsymbol{X}$. However, the model does not explicitly account for excess zeros, and the theoretical properties of parameter estimation and factor number selection remain unexplored in high-dimensional settings, where the number of count variables $p$ is close to or even exceeds the sample size $n$.  In this paper, we aim to address these limitations. Before proceeding, we present a useful result that establishes a connection between multinomial regression and Poisson regression.

\begin{proposition}\label{pro1}
    Assume that $X_{ij}$ are independent Poisson random variables with log means $\mu_i + \alpha_j + \boldsymbol{\gamma}_j^\top \boldsymbol{s}_{{y_i}}$, for $i = 1, \ldots, n$ and $j=1, \ldots, p$. If $\mu_i=\log{\left\{m_i/\sum_{j=1}^p \exp(\alpha_j + \boldsymbol{\gamma}_j^\top \boldsymbol{s}_{{y_i}}) \right\}}$ and $m_i = \sum_{j=1}^p x_{ij} > 0$, then the log-likelihood of the Poisson model coincides with that of the multinomial model specified by \eqref{1117e1} and \eqref{1117e2}, up to an additive constant independent of the regression parameters. 
\end{proposition}

Note that DMR uses $\mu_i = \log(m_i)$ as the offset, a simplification that facilitates parallel estimation through separate Poisson regressions. However, this simplification generally breaks the likelihood equivalence established in Proposition~\ref{pro1}. Motivated by this result, we introduce sample-specific intercepts as unknown parameters rather than using prespecified offsets. To further accommodate excess zeros and residual dependencies among count variables, we incorporate a hurdle structure and shared latent factors, leading to the following factor-augmented hurdle Poisson (FAHP) model: 
\begin{equation}\label{model}
    \left\{
\begin{array}{ll}
    \displaystyle \mathbf{1}\left(X_{ij} > 0 \right)  \sim \text{Bernoulli}\left\{\frac{\exp  \left(\mu_{1i} + \alpha_{1j} + \boldsymbol{b}_{1j}^{\top} \boldsymbol{f}_i + \boldsymbol{\gamma}_{1j}^{\top} \boldsymbol{s}_{y_i}\right)}{1+\exp \left(\mu_{1i} + \alpha_{1j} + \boldsymbol{b}_{1j}^{\top} \boldsymbol{f}_i + \boldsymbol{\gamma}_{1j}^{\top} \boldsymbol{s}_{y_i}\right)} \right\},\\
    \displaystyle  X_{ij} -1  \mid X_{ij}>0  \sim \text{Poisson}\left\{ \exp\left(\mu_{2i} + \alpha_{2j} + \boldsymbol{b}_{2j}^{\top} \boldsymbol{f}_i + \boldsymbol{\gamma}_{2j}^{\top} \boldsymbol{s}_{y_i}\right) \right\}, 
\end{array}
\right.
\end{equation}
where  $\boldsymbol{f}_i$ is a $q$-dimensional vector of latent factors shared by the two components, and  $\boldsymbol{b}_{1j}$ and $\boldsymbol{b}_{2j}$ are the corresponding loading vectors. For each component $k=1,2$, $\mu_{ki}$ and $\alpha_{kj}$ are the sample-specific and feature-specific intercepts, respectively, and $\boldsymbol{\gamma}_{kj}$ is the regression coefficient vector associated with $\boldsymbol{s}_{y_i}$. Conditional on the response, latent factors, and sample-specific intercepts, the count variables are assumed to be independent. The shared latent factors allow the model to capture residual dependencies among count variables as well as common sources of variation underlying the presence and intensity of counts.

The FAHP model is closely related to several existing inverse regression models. When $q = 0$, it has a hurdle regression structure similar to that of HDMR \citep{kelly2021text}, but with unknown sample-specific intercepts. In the absence of zeros, only the positive count component is needed, yielding a factor-augmented Poisson regression model for the shifted counts, which is closely related to the probabilistic multinomial regression model of \citet{pang2023factor}. Without latent factors, this component becomes a Poisson regression model with sample-specific intercepts. 

Let $\omega_{j} = \mathbf{1}\left( X_{j} > 0 \right)$, and  define $\boldsymbol{\omega} = (\omega_1, \ldots, \omega_p)^{\top}$,  $\mathbf{B}_1 = (\boldsymbol{b}_{11}, \ldots, \boldsymbol{b}_{1p})^\top$, $\mathbf{B}_2 = (\boldsymbol{b}_{21}, \ldots, \boldsymbol{b}_{2p})^\top$, $\boldsymbol{\Gamma}_1 = (\boldsymbol{\gamma}_{11}, \ldots, \boldsymbol{\gamma}_{1p})^\top$, and $\boldsymbol{\Gamma}_2 = (\boldsymbol{\gamma}_{21}, \ldots, \boldsymbol{\gamma}_{2p})^\top$.  The following proposition establishes the SDR property of the FAHP model, providing a theoretical basis for using low-dimensional scores in the forward regression of $Y$ onto $\boldsymbol{X}$. 

\begin{proposition}\label{pro-suff}
    Under model~\eqref{model} for fixed sample-specific intercepts,
\begin{equation*} Y \perp \!\!\! \perp \boldsymbol{X} \mid \left\{ \left( \mathbf{B}_1,  \boldsymbol{\Gamma}_1 \right)^\top \boldsymbol{\omega},  \left( \mathbf{B}_2,   \boldsymbol{\Gamma}_2 \right)^\top \left(\boldsymbol{X}-\boldsymbol{\omega}\right) \right\}.
\end{equation*}
\end{proposition}

The hurdle structure decomposes the count vector $\boldsymbol{X}$ into two vectors, $\boldsymbol{\omega}$ and \( \boldsymbol{X} - \boldsymbol{\omega}\), both of which are elementwise nonlinear transformations of $\boldsymbol{X}$. By Proposition~\ref{pro-suff}, the reduction scores are linear combinations of $\boldsymbol{\omega}$ and \( \boldsymbol{X} - \boldsymbol{\omega}\), respectively, but are nonlinear functions of $\boldsymbol{X}$. By treating $\boldsymbol{\omega}$ and \( \boldsymbol{X} - \boldsymbol{\omega} \) as two groups of predictors, FAHP falls within the framework of groupwise sufficient dimension reduction \citep{cook2008principal,li2010groupwise} for \textcolor{black}{predictors of mixed types (binary and count predictors)} \citep{bura2022sufficient}.

\section{Parameter estimation and model selection}\label{sec-para}

In this section, we first assume that the number of latent factors $q$ is known. Given $q$, we adopt a joint estimation approach for the model parameters and latent factors, treating the latter as unknown but fixed \citep{zhu2016personalized,chen2020structured,chen2022determining}. We then introduce an information criterion for selecting the number of latent factors.

\subsection{Maximum joint likelihood estimation}\label{subsec-max}

Let $\X = (\x_1, \ldots, \x_n)^{\top}$ and $\y=(y_1, \ldots , y_n)^{\top}$, where $\x_i = (x_{i1}, \ldots, x_{ip})^{\top}$ and $y_i$ denote the $i$-th observation of $\boldsymbol{X}$ and $Y$, respectively.  Define the parameter set $ \mathbf{\Theta} = \left\{ \boldsymbol{\mu}_1, \boldsymbol{\mu}_2, \mathbf{F}, \mathbf{\Phi}_1, \mathbf{\Phi}_2 \right\}$, where $\boldsymbol{\mu}_1=\left(\mu_{11}, \ldots, \mu_{1n} \right)^{\top}$, $\boldsymbol{\mu}_2=\left(\mu_{21}, \ldots, \mu_{2n} \right)^{\top}$, $\mathbf{F} = \left(\boldsymbol{f}_1, \ldots, \boldsymbol{f}_n \right)^{\top}$, and $\mathbf{\Phi}_k=\left(\boldsymbol{\phi}_{k1}, \ldots, \boldsymbol{\phi}_{kp} \right)^{\top}$, with $\boldsymbol{\phi}_{kj}=\left( \alpha_{kj}, \boldsymbol{b}_{kj}^{\top}, \boldsymbol{\gamma}_{kj}^{\top} \right)^{\top}$ for $k=1,2$. Let $\omega_{ij}=\mathbf{1}\left(x_{ij}>0\right)$.  Omitting terms that do not depend on $\mathbf{\Theta}$, the joint log-likelihood conditional on $\boldsymbol{y}$ is given by
\begin{equation*}\label{eq-log}
\begin{aligned}
{L} \left(\mathbf{\Theta}; \mathbf{X}, \boldsymbol{y}\right)  & =\sum_{i=1}^n  \sum_{j=1}^p \left\{ L_{1ij}\left(  \mu_{1i}, \boldsymbol{f}_i,   \boldsymbol{\phi}_{1j}; {x}_{ij}, {y}_i \right) + L_{2ij} \left(   \mu_{2i}, \boldsymbol{f}_i,   \boldsymbol{\phi}_{2j}; {x}_{ij}, {y}_i \right)\right\},
\end{aligned}
\end{equation*}
where 
\begin{equation*}
\begin{aligned}
    {L}_{1ij} \left(  \mu_{1i}, \boldsymbol{f}_i,   \boldsymbol{\phi}_{1j}; {x}_{ij}, {y}_i \right) = & \left(1-\omega_{i j}\right) \log \left\{\frac{1}{1+\exp \left(\mu_{1i} + \alpha_{1j} + \boldsymbol{b}_{1j}^{\top} \boldsymbol{f}_i + \boldsymbol{\gamma}_{1j}^{\top} \boldsymbol{s}_{y_i}\right)}\right\}  \\
    & + \omega_{i j} \log \left\{\frac{\exp \left(\mu_{1i} + \alpha_{1j} + \boldsymbol{b}_{1j}^{\top} \boldsymbol{f}_i + \boldsymbol{\gamma}_{1j}^{\top} \boldsymbol{s}_{y_i}\right)}{1+\exp \left(\mu_{1i} + \alpha_{1j} + \boldsymbol{b}_{1j}^{\top} \boldsymbol{f}_i + \boldsymbol{\gamma}_{1j}^{\top} \boldsymbol{s}_{y_i}\right)}\right\}
\end{aligned}
\end{equation*}
and
\begin{equation*}
\begin{aligned}
        {L}_{2ij} \left(   \mu_{2i}, \boldsymbol{f}_i,   \boldsymbol{\phi}_{2j}; {x}_{ij}, {y}_i \right) =& \ \omega_{i j}\left\{\left(x_{i j}-1\right)\left(\mu_{2i} + \alpha_{2j} + \boldsymbol{b}_{2j}^{\top} \boldsymbol{f}_i +  \boldsymbol{\gamma}_{2j}^{\top} \boldsymbol{s}_{y_i}\right) \right. \\
        & \left. -\exp \left(\mu_{2i} + \alpha_{2j} + \boldsymbol{b}_{2j}^{\top} \boldsymbol{f}_i + \boldsymbol{\gamma}_{2j}^{\top} \boldsymbol{s}_{y_i}\right)\right\}.
\end{aligned}
\end{equation*}

We consider the following constrained maximum joint likelihood estimation problem: 
\begin{equation*}
    \textcolor{black}{\widehat{\mathbf{\Theta}}} = \argmax_{\mathbf{\Theta}\in \mathcal{F}} {L} \left(\mathbf{\Theta}; \mathbf{X}, \boldsymbol{y}\right),
\end{equation*}
where $\mathcal{F}$ is a bounded feasible set to be specified below. The decomposition of the joint log-likelihood leads to an alternating maximization strategy consisting of two steps: 

(S1) For fixed $\boldsymbol{\mu}_1$, $\boldsymbol{\mu}_2$, and $\F$, we update $\mathbf{\Phi}_1$ and $\mathbf{\Phi}_2$ by solving 
\begin{equation}\label{241208e1}
     \argmax_{{{\boldsymbol{\phi}}}_{1j} }  \sum_{i=1}^n {L}_{1ij}\left(  \mu_{1i}, \boldsymbol{f}_i, {\boldsymbol{\phi}}_{1j}; x_{ij}, {y}_{i}\right)
\end{equation}
and 
\begin{equation}\label{241208e2}
    \argmax_{{{\boldsymbol{\phi}}}_{2j} }  \sum_{i=1}^n {L}_{2ij}\left( \mu_{2i}, \boldsymbol{f}_i, {\boldsymbol{\phi}}_{2j}; x_{ij}, {y}_{i}\right),
\end{equation}
for $j = 1, \ldots, p.$

(S2) For fixed $\mathbf{\Phi}_1$ and $\mathbf{\Phi}_2$, we update $\boldsymbol{\mu}_1$, $\boldsymbol{\mu}_2$, and $\F$ by solving 
\begin{equation}\label{241208e3}
\begin{aligned}
\argmax_{\boldsymbol{f}_i, \mu_{1i}, \mu_{2i} }  \sum_{j=1}^p   \left\{ {L}_{1ij}\left(  \mu_{1i}, \boldsymbol{f}_i, {\boldsymbol{\phi}}_{1j}; x_{ij}, {y}_{i}\right) + {L}_{2ij}\left(  \mu_{2i}, \boldsymbol{f}_i, {\boldsymbol{\phi}}_{2j}; x_{ij}, {y}_{i}\right)  \right\},
\end{aligned}
\end{equation}
for $i = 1, \ldots, n$. 

Within each step, the subproblems can be solved independently and, therefore, in parallel. Specifically, we use the iteratively reweighted least squares method to solve \eqref{241208e1} and \eqref{241208e2}, and the Nelder--Mead algorithm to solve \eqref{241208e3}.

To facilitate theoretical analysis (see Section~\ref{thm}), we restrict $\mathbf{\Theta}$ to a bounded feasible set \citep{chen2020structured,zhang2022joint} defined by 
\begin{equation*}\label{space}
\begin{aligned}
\mathcal{F}  \left( C_1, C_2, C_3\right)=  \Big\{\mathbf{\Theta}: {} & \left( \mu_{1i}^2 +  \mu_{2i}^2 + \left\| \boldsymbol{f}_i\right\|^2 +\left\|\boldsymbol{s}_{y_i}\right\|^2+1\right)^{\frac{1}{2}} \leq C_1,  \left\|\boldsymbol{\phi}_{1j}\right\| \leq C_2,   \left\|\boldsymbol{\phi}_{2j}\right\|\leq C_3, \\
& i=1, \ldots, n,\ j=1, \ldots, p\Big\},
\end{aligned}
\end{equation*}
where $C_1, C_2$ and $C_3$ are positive constants and $\left\|\cdot\right\|$ denotes the Euclidean norm. After each iteration of alternating maximization, $\mathbf{\Theta}$ is projected onto the feasible set $\mathcal{F}\left(C_1, C_2, C_3\right)$. Specifically, if $\| \boldsymbol{\phi}_{1j} \| > C_2$, we replace ${\boldsymbol{\phi}}_{1j}$ with $C_2 {\boldsymbol{\phi}}_{1j} /\left\|{\boldsymbol{\phi}}_{1j}\right\|$; otherwise, it remains unchanged. The same procedure is applied to ${\boldsymbol{\phi}}_{2j}$ with radius $C_3$. For the sample-specific parameters, let $\boldsymbol{a}_i=\left(\mu_{1i}, \mu_{2i}, \boldsymbol{f}_i^{\top}\right)^{\top}$ and define
$R_i=\left(C_1^2-\left\|\boldsymbol{s}_{y_i}\right\|^2-1\right)^{1/2}$,
where $C_1$ is chosen such that $R_i>0$ for all $i$. If $\left\|\boldsymbol{a}_i\right\|>R_i$, we replace $\boldsymbol{a}_i$ with $R_i\boldsymbol{a}_i/\left\|\boldsymbol{a}_i\right\|$; otherwise, it remains unchanged. Let $\mathcal{P}_{\mathcal{F}}\left(\cdot \right)$ denote the resulting projection operator. The projected alternating maximization algorithm is summarized in Algorithm~\ref{algo-pgd}.

\begin{algorithm}
\caption{The Projected Alternating Maximization Algorithm}\label{algo-pgd}
\DontPrintSemicolon
\SetAlgoLongEnd
\SetKwFor{For}{for}{do}{end for}
\SetKwFor{While}{while}{do}{end}
\KwIn{\color{black}$\mathbf{X}$, $\boldsymbol{y}$, the vector of basis functions $\boldsymbol{s}_y$, the candidate number of factors $q$, and constants $C_1$, $C_2$, and $C_3$; \;}
\noindent \textcolor{black}{Set $t=0$ and initialize $\mathbf{\Theta}$ at $\mathbf{\Theta}^{(0)}\in \mathcal{F}$;} \;

\While{ {\rm the convergence criterion is not met} }{
\For{ $j = 1, \ldots , p$ {\rm (in parallel)} }{
\begingroup\color{black}
\begin{equation*}
    {{\boldsymbol{\phi}}}_{1j}^{(t+1)} = \argmax_{{{\boldsymbol{\phi}}}_{1j} }  \sum_{i=1}^n {L}_{1ij}\left(  \mu_{1i}^{(t)}, \boldsymbol{f}_i^{(t)}, {\boldsymbol{\phi}}_{1j}; x_{ij}, {y}_{i}\right);
\end{equation*}
\endgroup
\begingroup\color{black}
\begin{equation*}
    {{\boldsymbol{\phi}}}_{2j}^{(t+1)} = \argmax_{{{\boldsymbol{\phi}}}_{2j} }  \sum_{i=1}^n {L}_{2ij}\left( \mu_{2i}^{(t)}, \boldsymbol{f}_i^{(t)}, {\boldsymbol{\phi}}_{2j}; x_{ij}, {y}_{i}\right);
\end{equation*}
\endgroup 
}

\For{ $i = 1, \ldots , n$ {\rm (in parallel)} }{
\begingroup\color{black}
\begin{equation*}
\begin{aligned}
\left( {\boldsymbol{f}}_i^{(t+1)},  {\mu}_{1i}^{(t+1)}, {\mu}_{2i}^{(t+1)}\right)=\argmax_{\boldsymbol{f}_i, \mu_{1i}, \mu_{2i} }  \sum_{j=1}^p  & \left\{ {L}_{1ij}\left(  \mu_{1i}, \boldsymbol{f}_i, {\boldsymbol{\phi}}_{1j}^{(t+1)}; x_{ij}, {y}_{i}\right) \right. \\
& + \left. {L}_{2ij}\left(  \mu_{2i}, \boldsymbol{f}_i, {\boldsymbol{\phi}}_{2j}^{(t+1)}; x_{ij}, {y}_{i}\right)  \right\} ;
\end{aligned}
\end{equation*}
\endgroup
}
\noindent \textcolor{black}{${\mathbf{\Theta}^{(t+1)}} \longleftarrow \mathcal{P}_{\mathcal{F}}\left({\mathbf{\Theta}}^{(t+1)}\right)$;}  \;

\noindent $t \longleftarrow t+1$;
}

\KwOut{\color{black} $\textcolor{black}{\widehat{\mathbf{\Theta}}} = {\mathbf{\Theta}^{(t)}}$. \;}

\end{algorithm}

\subsection{Determining the number of factors}\label{determining}

Determining the number of factors is an important issue in factor modeling. Common approaches include information criteria \citep{bai2002determining,chen2022determining,liu2023generalized}, eigenvalue-based methods \citep{lam2011estimation, ahn2013eigenvalue,jentsch2021poisson}, and cross-validation \citep{jin2021factor,xu2021zero,kidzinski2022generalized}. In this paper, we select the number of factors using the following information criterion
\begin{equation*}\label{hic}
{\rm IC}(q)= {L}  \left(\textcolor{black}{\widehat{\mathbf{\Theta}}}^q; \mathbf{X}, \boldsymbol{y}\right)  - g(q, n, p),
\end{equation*}
where $q$ is a candidate number of factors, $\textcolor{black}{\widehat{\mathbf{\Theta}}}^q$ is the corresponding maximum joint likelihood estimator, and  $g(q, n, p)$ is a prespecified penalty function. The estimated number of factors is given by $ \textcolor{black}{\widehat{q}} = \arg\max_{q\in\mathcal{Q}} {\rm IC}(q)$, where $\mathcal{Q}$ is a prespecified set of candidate numbers of factors.

\textcolor{black}{Motivated by information criteria for factor models \citep{bai2002determining,jentsch2021poisson}, we consider two penalty functions with a common factor $D(q,n,p)=2p(q+1+d)+(q+2)n$, where $d$ is the dimension of $\boldsymbol{s}_{y_i}$. The two penalty functions are given by}
{\color{black}
\begin{equation*}
g_1(q,n,p)=D(q,n,p)\log\left\{\frac{np}{n+p}\right\},\qquad g_2(q,n,p)=D(q,n,p)\log\{\min(n,p)\}.
\end{equation*}
}
\textcolor{black}{The corresponding information criteria are denoted by IC$_1$ and IC$_2$, respectively.}

\section{Theoretical properties}\label{thm}

We begin by introducing some notation. Let $\M_1 = (m_{1ij})$ and $\M_2 = (m_{2ij})$ denote the natural parameter matrices, where $ m_{1ij} = \mu_{1i} + \alpha_{1j} + \boldsymbol{b}_{1j}^{\top} \boldsymbol{f}_i + \boldsymbol{\gamma}_{1j}^{\top} \boldsymbol{s}_{y_i} $ and $m_{2ij} = \mu_{2i} + \alpha_{2j} + \boldsymbol{b}_{2j}^{\top} \boldsymbol{f}_i + \boldsymbol{\gamma}_{2j}^{\top} \boldsymbol{s}_{y_i}$, for $i = 1, \ldots, n$ and $j = 1, \ldots, p$. Let $\mathbf{\Pi}  = (\pi_{ij})$ and $\mathbf{\Lambda} = (\lambda_{ij})$, where ${\rm logit}(\pi_{ij}) = m_{1ij}$ and $\log(\lambda_{ij}) = m_{2ij}$.  We assume that the observed data are generated from model~\eqref{model}, with true values $q= q^*$ and $ \mathbf{\Theta^*} = \left\{ \boldsymbol{\mu}_1^*, \boldsymbol{\mu}_2^*, \mathbf{F}^*, \mathbf{\Phi}_1^*, \mathbf{\Phi}_2^* \right\}$. The corresponding true values for $\M_1$, $\M_2$, $\mathbf{\Pi}$, and $\mathbf{\Lambda}$ are denoted by $\M_1^*$, $\M_2^*$, $\mathbf{\Pi}^*$, and $\mathbf{\Lambda}^*$, respectively.   For a candidate value $q$, the corresponding estimators obtained from the maximum joint likelihood estimator are denoted by $\textcolor{black}{\widehat{\M}}_1$, $\textcolor{black}{\widehat{\M}}_2$, $\textcolor{black}{\widehat{\mathbf{\Pi}}}$, and $\textcolor{black}{\widehat{\mathbf{\Lambda}}}$, respectively. 

Let $\pi^* = \sum_{i=1}^n \sum_{j=1}^p \pi^*_{ij}$ denote the expected number of nonzero entries in $\mathbf{X}$, and let $q_{\rm max}$ be a fixed integer such that $q^* \leq q_{\rm max} <
\min\{n, p\}$. The following theorem establishes a \textcolor{black}{nonasymptotic bound} on the Frobenius norm error of the estimated natural parameter matrices. 

\begin{theorem}[Finite-sample error]\label{thm-finite}
\emergencystretch=2em\relax
    Assume that the true parameter vector $\mathbf{\Theta}^*$ belongs to the feasible set $\mathcal{F}(C_1, C_2, C_3)$.  If $q^* \leq q \leq q_{\rm max}$, then with probability at least $1-\left(\pi^* \right)^{-1}- 2(n+p)^{-1}$, 
\begin{equation*}
\begin{aligned}
\left\|\left(\textcolor{black}{\widehat{\M}}_1, \textcolor{black}{\widehat{\M}}_2\right) - \left(\M_1^*, \M_2^*\right)\right\|_F 
 \leq &  \sqrt{q+d+2} \left\{  \kappa_1(\sqrt{n} \vee \sqrt{p})+\kappa_2 \sqrt{\log(n+p)} \right.\\
 & \left. +\kappa_3 \log (\pi^*) \sqrt{\log (n+p)} \right\}, 
\end{aligned}
\end{equation*} 
where $\kappa_1, \kappa_2, \kappa_3$ are positive constants depending only on $C_1, C_2, C_3$. The explicit forms of these constants are provided in the Supplementary Materials.
\end{theorem}

The following theorem establishes a minimax lower bound that matches the rate in Theorem~\ref{thm-finite} when $q^*$ and $d$ are fixed.

\begin{theorem}[Lower bound]\label{prop-lower}
    Suppose $q = q^*$ and $\left(q^*+d+2\right)^2\left(n+p\right) \leq \pi^*$. Then there exist positive constants  $c_0$, $n_0$, $p_0$, depending only on $C_1, C_2$, $C_3$, such that for any $n > n_0, p > p_0$, and any estimators $\widetilde{\M}_1$ and $\widetilde{\M}_2$, 
\begin{equation*}
\sup _{\mathbf{M}^{ *}_1, \mathbf{M}^{ *}_2 \in \mathcal{F}(C_1, C_2, C_3)} \mathbb{P}\left(\frac{C_{n p}}{\sqrt{n p}}\left\|\left(\widetilde{\M}_1, \widetilde{\M}_2\right) - \left(\M_1^*, \M_2^*\right) \right\|_F \geq \frac{q^* + d+2}{c_0} \right) \geq \frac{1}{2},
\end{equation*}
where $C_{n p} = \min \{\sqrt{n} , \sqrt{p} \}$. 
\end{theorem}

Theorem~\ref{thm-finite} directly yields the following convergence rate as both $n$ and $p$ tend to infinity.

\begin{theorem}[Asymptotic error]\label{thm-asy}
Assume that the conditions of Theorem~\ref{thm-finite} hold and that $d$ is fixed.  Then, as $n, p \longrightarrow \infty$, 
\begin{equation*}
\begin{aligned}
\frac{1}{\sqrt{n p}}\left\|\left(\textcolor{black}{\widehat{\M}}_1, \textcolor{black}{\widehat{\M}}_2\right) - \left(\M_1^*, \M_2^*\right) \right\|_F=O_p\left(\frac{1}{C_{n p}}\right).
\end{aligned}
\end{equation*}
\end{theorem}

\textcolor{black}{Together, Theorems~\ref{prop-lower} and~\ref{thm-asy} establish the minimax optimality of the convergence rate when $q = q^*$ and $q^*$ and $d$ are fixed. Similar convergence rates have been established for linear factor models \citep{bai2003inferential,bai2016maximum}, \textcolor{black}{Poisson models with reduced rank} \citep{jentsch2021poisson}, and generalized factor models \citep{chen2022determining}. The following result is a corollary of Theorem~\ref{thm-asy}. }

\begin{corollary}\label{coro-para}
Assume that the conditions of Theorem~\ref{thm-finite} hold. Then, as $n, p \longrightarrow \infty$,
\begin{equation*}
\begin{aligned}
\frac{1}{\sqrt{n p}}\left\|\textcolor{black}{\widehat{\mathbf{\Pi}}}-\mathbf{\Pi}^*\right\|_F =O_p\left(\frac{1}{C_{np}}\right)
\end{aligned}
\end{equation*}
and 
\begin{equation*}
\begin{aligned}
\frac{1}{\sqrt{n p}}\left\|\textcolor{black}{\widehat{\mathbf{\Lambda}}}-\mathbf{\Lambda}^*\right\|_F =O_p\left(\frac{1}{C_{np}}\right).
\end{aligned}
\end{equation*}
\end{corollary}

\textcolor{black}{This corollary establishes convergence rates for the success probabilities in the binary component and the Poisson mean parameters in the positive count component.}

For any integer $k > 0$, let $  \mathcal{O}_k = \left\{\mathbf{O} \in \mathbb{R}^{k \times k}: 
 \mathbf{O}^{\top}\mathbf{O}=\mathbf{I}_k\right\}$ denote the set of $k \times k$ orthogonal matrices. Combining Theorem~\ref{thm-asy} with a variant of the Davis--Kahan theorem \citep{yu2015useful} yields the following result.

\begin{corollary}\label{thm-sdr}
    Assume that the conditions of Theorem~\ref{thm-asy} hold and \textcolor{black}{that the $(q^*+d+2)$ nonzero singular values of $\M^*_1/\sqrt{np}$ and $\M^*_2/\sqrt{np}$ are bounded away from zero and infinity.} If $q=q^*$, then, for $k=1,2$,
\begin{equation*}
\begin{aligned}
\min _{\mathbf{O}\in  \mathcal{O}_q} \left\{ \frac{1}{\sqrt{p}}\left\|\textcolor{black}{\widehat{\mathbf{B}}}_{k}\mathbf{O}-\mathbf{B}_{k}^*\right\|_F \right\}=O_p\left(\frac{1}{C_{np}}\right), 
\end{aligned}
\end{equation*}
\begin{equation*}
\begin{aligned}
 \min _{\mathbf{O}\in  \mathcal{O}_d} \left\{  \frac{1}{\sqrt{ p}}\left\|\textcolor{black}{\widehat{\mathbf{\Gamma}}}_{k}\mathbf{O}-\mathbf{\Gamma}_{k}^*\right\|_F \right\} =O_p\left(\frac{1}{C_{np}}\right),
\end{aligned}
\end{equation*}
and 
\begin{equation*}
\begin{aligned}
\min _{\mathbf{O}\in  \mathcal{O}_q} \left\{ \frac{1}{\sqrt{n }}\left\|\textcolor{black}{\widehat{\mathbf{F}}}\mathbf{O}-\mathbf{F}^*\right\|_F \right\}=O_p\left(\frac{1}{C_{np}}\right).
\end{aligned}
\end{equation*}
\end{corollary}

\textcolor{black}{The condition on the singular values of $\M^{*}_1$ and $\M^{*}_2$ is similar to Condition~3 in \citet{jiang2019sufficient}, Condition~(C4) in \citet{liu2023generalized}, and Assumption~2.2 in \citet{fan2023latent}. The convergence rates in Corollary~\ref{thm-sdr} are consistent with those established by \citet{bai2003inferential} and \citet{jentsch2021poisson}. }

The following theorem establishes the model selection consistency of the information criterion introduced in Section~\ref{determining}.

\begin{theorem}[Model selection consistency]\label{thm-facnum}
\emergencystretch=2em\relax
Assume that the true parameter vector $\mathbf{\Theta}^*$ belongs to the feasible set $\mathcal{F}(C_1, C_2, C_3)$, that $d$ is fixed, and that the singular value condition in Corollary~\ref{thm-sdr} holds. Suppose that the positive penalty function  \( g(q, n, p) \) increases in $q$ and satisfies  \( g(q, n, p) = o\left( {np} \right)
\) for all candidate values of $q$, and \(
\left( {n} \vee {p}\right)/\left\{ g(q, n, p) - g(q^*, n, p) \right\} = o(1)
\) for all candidate values $q > q^*$. Then, as $n, p \longrightarrow \infty$, $\mathbb{P}(\textcolor{black}{\widehat{q}}=q^*) \longrightarrow 1$.
\end{theorem}

\textcolor{black}{The condition \( g(q, n, p) = o\left( {np} \right) \) ensures that the probability of underestimating the number of factors tends to zero, whereas the condition \( \left( {n} \vee {p}\right)/\left\{ g(q, n, p) - g(q^*, n, p) \right\} = o(1) \) for $q > q^*$ ensures that the probability of overestimating the number of factors tends to zero.  Similar conditions on the penalty function were imposed by \citet{bai2002determining} for linear factor models. Both penalty functions introduced in Section~\ref{determining} satisfy the conditions in Theorem~\ref{thm-facnum}.}

\section{Simulation studies}\label{sec-simu}

In this section, we evaluate the performance of FAHP in terms of subspace estimation, prediction, and selection of the number of factors using simulated data. We also compare FAHP with competing methods.

\subsection{Data generation \textcolor{black}{process} and competing methods}\label{simu-setup}

We consider five examples. In Examples~\ref{ex-un} and~\ref{ex-bin}, the count vectors are generated from model~\eqref{model} given the response, which is continuous in Example~\ref{ex-un} and binary in Example~\ref{ex-bin}.

\begin{example}[Continuous response]\label{ex-un}\upshape
We set the number of factors to $q=1$. We draw $y_i$ independently from $U(-2,2)$ and center the responses. We set $\boldsymbol{s}_{y_i}=y_i$, so that $d=1$, and draw $\boldsymbol{\gamma}_{1j}$ and $\boldsymbol{\gamma}_{2j}$ independently from $U(-1,1)$. We draw the factors $\boldsymbol{f}_i$ independently from $U(-2,2)$. The loadings $\boldsymbol{b}_{1j}$ and $\boldsymbol{b}_{2j}$, the sample-specific intercepts $\mu_{1i}$ and $\mu_{2i}$, and the feature-specific intercepts $\alpha_{2j}$ in the positive count component are drawn independently from $U(-1,1)$. The feature-specific intercepts $\alpha_{1j}$ in the binary component are independently drawn from $U(a-1,a+1)$, where $a$ controls the proportion of zeros.
\end{example}

\begin{example}[Binary response]\label{ex-bin}\upshape
The setting is the same as in \textbf{Example~\ref{ex-un}}, except that the response is binary. In each of the training and test sets, the first half of the responses equal $1$ and the remaining half equal $-1$.
\end{example}

Three additional examples and their results are presented in the Supplementary Materials. Examples~3 and~4 follow the settings of Examples~\ref{ex-un} and~\ref{ex-bin}, respectively, but with $q=2$. Example~5 uses a forward design to assess performance under model misspecification.

Across the five examples, we consider three levels of zero inflation (mild, moderate, and marked) by setting $a=1.1$, $0$, and $-1$, corresponding to approximately 30\%, 50\%, and 70\% zeros, respectively. Both $n$ and $p$ take values in $\{100,200,300\}$, yielding nine configurations of $(n,p)$. Each configuration is replicated independently 100 times at each level of zero inflation. In each replication, we generate $2n$ samples, of which the first $n$ form the training set and the remaining $n$ form the test set. The parameters are estimated on the training set, while prediction and conditional independence testing are conducted on the test set.

We compare FAHP with four competing methods. {(1) Generalized factor model (GFM, \citealp{liu2023generalized}).}
We separately fit a binomial GFM to the indicators $(\omega_{ij})$ and a Poisson GFM to the shifted counts $(X_{ij}-\omega_{ij})$, each with $q+1$ factors to match the dimension of the corresponding reduction subspace for a fair comparison. {(2) Groupwise minimum average variance estimation (gMAVE, \citealp{li2010groupwise}).}
gMAVE treats $\boldsymbol{\omega}$ and $\boldsymbol{X}-\boldsymbol{\omega}$ as two groups of predictors and estimates $q+1$ reduction directions for each group. gMAVE requires the sample size to be no smaller than the total number of predictors, so we apply it only when $n\geq 2p$ and mark the other cases with ``/'' in the tables. {(3) Factor augmented inverse regression (FAIR, \citealp{pang2023factor}).}
FAIR fits a multinomial inverse regression model with latent factors to the count vector. For subspace comparison, we compare the subspace spanned by its loading and regression coefficient vectors with the column space of $(\mathbf{B}_2,\boldsymbol{\Gamma}_2)$. {(4) Hurdle distributed multinomial regression (HDMR, \citealp{kelly2021text}).}
HDMR estimates a single response-related direction for each component and does not incorporate latent factors. It is therefore excluded from the subspace comparison and included only in the prediction comparisons and the conditional independence tests.

\subsection{Evaluation of the estimated subspaces}\label{simu-sup}

Let $\operatorname{span}(\cdot)$ denote the column space of a matrix. We compare the estimated subspaces $\operatorname{span}(\widehat{\mathbf{B}}_1,\widehat{\boldsymbol{\Gamma}}_1)$ and $\operatorname{span}(\widehat{\mathbf{B}}_2,\widehat{\boldsymbol{\Gamma}}_2)$ with their true counterparts using the vector correlation coefficient (VCC) and the trace correlation coefficient (TCC) \citep{ye2003using}. For both measures, values closer to 1 indicate more accurate subspace estimation.

Tables~\ref{tab-unq1-est-B2} and~\ref{tab-binq1-est-B2} report the VCC and TCC for $\operatorname{span}(\mathbf{B}_2,\boldsymbol{\Gamma}_2)$ in Examples~\ref{ex-un} and~\ref{ex-bin}. Across all configurations and at all three levels of zero inflation, FAHP achieves the highest VCC and TCC. GFM and FAIR are the next best-performing methods, whereas gMAVE performs worst, likely because it involves nonparametric regression with $2p$ predictors. The estimation accuracy of FAHP improves considerably as $n$ increases and is relatively insensitive to $p$, although the results in Section~B.4 of the Supplementary Materials show that it improves with $p$ when $p<n$. As the proportion of zeros increases, the estimation accuracy of GFM and FAIR drops substantially, whereas that of FAHP decreases to a much lesser extent. Consequently, the advantage of FAHP is most pronounced under marked zero inflation. Tables~S1 and~S2 in the Supplementary Materials show the same ordering of the methods for $\operatorname{span}(\mathbf{B}_1,\boldsymbol{\Gamma}_1)$.

\begin{table}[p]
\centering
\caption{Means and standard deviations (in parentheses) of the vector correlation coefficient (VCC) and the trace correlation coefficient (TCC) between the true dimension reduction subspace $\operatorname{span}(\mathbf{B}_2,\boldsymbol{\Gamma}_2)$ and its estimate in \textbf{Example~\ref{ex-un}}, based on 100 data replications for GFM, gMAVE, FAIR, and FAHP.}
\label{tab-unq1-est-B2}
\renewcommand{\arraystretch}{1.14}
\resizebox{\textwidth}{!}{
\begin{tabular}{cccccccccc}
\hline
& & \multicolumn{2}{c}{GFM} & \multicolumn{2}{c}{gMAVE} & \multicolumn{2}{c}{FAIR} & \multicolumn{2}{c}{FAHP} \\  
\cmidrule(r){3-4}\cmidrule(r){5-6}\cmidrule(r){7-8}\cmidrule(r){9-10}
& & VCC & TCC & VCC & TCC & VCC & TCC & VCC & TCC \\
\hline
{$n$} & {$p$} & \multicolumn{8}{c}{Mild zero inflation} \\
\hline
100 & 100 & 0.799 (0.074) & 0.896 (0.035) & / & / & 0.679 (0.159) & 0.833 (0.071) & 0.968 (0.005) & 0.984 (0.002) \\
    & 200 & 0.801 (0.105) & 0.899 (0.041) & / & / & 0.669 (0.167) & 0.828 (0.074) & 0.967 (0.005) & 0.983 (0.002) \\
    & 300 & 0.824 (0.026) & 0.908 (0.014) & / & / & 0.704 (0.141) & 0.846 (0.059) & 0.968 (0.004) & 0.984 (0.002) \\
200 & 100 & 0.845 (0.027) & 0.919 (0.014) & 0.009 (0.007) & 0.157 (0.041) & 0.741 (0.109) & 0.864 (0.053) & 0.984 (0.002) & 0.992 (0.001) \\
    & 200 & 0.857 (0.019) & 0.926 (0.010) & / & / & 0.733 (0.123) & 0.861 (0.058) & 0.984 (0.002) & 0.992 (0.001) \\
    & 300 & 0.854 (0.019) & 0.924 (0.010) & / & / & 0.733 (0.153) & 0.863 (0.063) & 0.977 (0.076) & 0.989 (0.028) \\
300 & 100 & 0.850 (0.058) & 0.923 (0.028) & 0.016 (0.013) & 0.217 (0.043) & 0.744 (0.118) & 0.867 (0.056) & 0.980 (0.086) & 0.992 (0.029) \\
    & 200 & 0.854 (0.082) & 0.926 (0.030) & / & / & 0.750 (0.147) & 0.873 (0.058) & 0.990 (0.001) & 0.995 (0.001) \\
    & 300 & 0.859 (0.060) & 0.927 (0.025) & / & / & 0.737 (0.159) & 0.865 (0.068) & 0.980 (0.098) & 0.992 (0.030) \\
\cmidrule(r){3-10}
{$n$} & {$p$} & \multicolumn{8}{c}{Moderate zero inflation} \\
\hline
100 & 100 & 0.586 (0.136) & 0.777 (0.060) & / & / & 0.472 (0.158) & 0.705 (0.082) & 0.947 (0.010) & 0.973 (0.005) \\
    & 200 & 0.616 (0.110) & 0.791 (0.047) & / & / & 0.488 (0.144) & 0.712 (0.072) & 0.946 (0.008) & 0.973 (0.004) \\
    & 300 & 0.639 (0.048) & 0.801 (0.027) & / & / & 0.510 (0.111) & 0.720 (0.065) & 0.948 (0.007) & 0.974 (0.004) \\
200 & 100 & 0.652 (0.100) & 0.812 (0.042) & 0.011 (0.009) & 0.158 (0.048) & 0.570 (0.085) & 0.758 (0.051) & 0.974 (0.004) & 0.987 (0.002) \\
    & 200 & 0.683 (0.069) & 0.828 (0.033) & / & / & 0.550 (0.142) & 0.751 (0.071) & 0.975 (0.003) & 0.988 (0.002) \\
    & 300 & 0.682 (0.045) & 0.827 (0.024) & / & / & 0.545 (0.147) & 0.749 (0.068) & 0.975 (0.003) & 0.988 (0.002) \\
300 & 100 & 0.662 (0.118) & 0.820 (0.050) & 0.013 (0.011) & 0.213 (0.044) & 0.525 (0.168) & 0.740 (0.083) & 0.982 (0.003) & 0.991 (0.001) \\
    & 200 & 0.696 (0.029) & 0.835 (0.017) & / & / & 0.563 (0.136) & 0.759 (0.064) & 0.983 (0.002) & 0.992 (0.001) \\
    & 300 & 0.686 (0.073) & 0.830 (0.034) & / & / & 0.566 (0.131) & 0.759 (0.069) & 0.984 (0.002) & 0.992 (0.001) \\
\cmidrule(r){3-10}
{$n$} & {$p$} & \multicolumn{8}{c}{Marked zero inflation} \\
\hline
100 & 100 & 0.399 (0.109) & 0.650 (0.061) & / & / & 0.289 (0.130) & 0.567 (0.081) & 0.855 (0.075) & 0.925 (0.038) \\
    & 200 & 0.419 (0.101) & 0.661 (0.048) & / & / & 0.300 (0.124) & 0.570 (0.073) & 0.860 (0.076) & 0.928 (0.036) \\
    & 300 & 0.444 (0.066) & 0.672 (0.038) & / & / & 0.327 (0.102) & 0.585 (0.062) & 0.885 (0.020) & 0.941 (0.011) \\
200 & 100 & 0.450 (0.082) & 0.680 (0.049) & 0.012 (0.010) & 0.153 (0.048) & 0.372 (0.127) & 0.624 (0.079) & 0.934 (0.085) & 0.968 (0.033) \\
    & 200 & 0.483 (0.081) & 0.701 (0.046) & / & / & 0.369 (0.122) & 0.624 (0.070) & 0.950 (0.011) & 0.975 (0.006) \\
    & 300 & 0.494 (0.044) & 0.706 (0.026) & / & / & 0.403 (0.094) & 0.642 (0.056) & 0.952 (0.006) & 0.976 (0.003) \\
300 & 100 & 0.455 (0.102) & 0.687 (0.055) & 0.017 (0.014) & 0.208 (0.045) & 0.354 (0.152) & 0.622 (0.083) & 0.945 (0.057) & 0.972 (0.028) \\
    & 200 & 0.496 (0.054) & 0.709 (0.032) & / & / & 0.410 (0.102) & 0.650 (0.058) & 0.969 (0.004) & 0.984 (0.002) \\
    & 300 & 0.497 (0.058) & 0.708 (0.033) & / & / & 0.400 (0.101) & 0.641 (0.062) & 0.969 (0.004) & 0.984 (0.002) \\
\hline
\end{tabular}
}
\end{table}

\begin{table}[p]
\centering
\caption{Means and standard deviations (in parentheses) of the vector correlation coefficient (VCC) and the trace correlation coefficient (TCC) between the true dimension reduction subspace $\operatorname{span}(\mathbf{B}_2,\boldsymbol{\Gamma}_2)$ and its estimate in \textbf{Example~\ref{ex-bin}}, based on 100 data replications for GFM, gMAVE, FAIR, and FAHP.}
\label{tab-binq1-est-B2}
\renewcommand{\arraystretch}{1.14}
\resizebox{\textwidth}{!}{
\begin{tabular}{cccccccccc}
\hline
& & \multicolumn{2}{c}{GFM} & \multicolumn{2}{c}{gMAVE} & \multicolumn{2}{c}{FAIR} & \multicolumn{2}{c}{FAHP} \\  
\cmidrule(r){3-4}\cmidrule(r){5-6}\cmidrule(r){7-8}\cmidrule(r){9-10}
& & VCC & TCC & VCC & TCC & VCC & TCC & VCC & TCC \\
\hline
{$n$} & {$p$} & \multicolumn{8}{c}{Mild zero inflation} \\
\hline
100 & 100 & 0.754 (0.148) & 0.877 (0.059) & / & / & 0.643 (0.205) & 0.819 (0.086) & 0.959 (0.010) & 0.979 (0.005) \\
    & 200 & 0.775 (0.122) & 0.885 (0.048) & / & / & 0.691 (0.152) & 0.839 (0.066) & 0.960 (0.006) & 0.980 (0.003) \\
    & 300 & 0.760 (0.148) & 0.880 (0.058) & / & / & 0.705 (0.111) & 0.844 (0.050) & 0.960 (0.006) & 0.980 (0.003) \\
200 & 100 & 0.799 (0.115) & 0.899 (0.047) & 0.009 (0.008) & 0.153 (0.042) & 0.742 (0.119) & 0.866 (0.051) & 0.980 (0.003) & 0.990 (0.002) \\
    & 200 & 0.800 (0.151) & 0.902 (0.053) & / & / & 0.746 (0.103) & 0.866 (0.046) & 0.980 (0.003) & 0.990 (0.002) \\
    & 300 & 0.822 (0.088) & 0.909 (0.038) & / & / & 0.746 (0.119) & 0.868 (0.049) & 0.981 (0.002) & 0.990 (0.001) \\
300 & 100 & 0.809 (0.122) & 0.904 (0.049) & 0.016 (0.014) & 0.233 (0.057) & 0.741 (0.132) & 0.866 (0.059) & 0.987 (0.002) & 0.994 (0.001) \\
    & 200 & 0.830 (0.076) & 0.913 (0.035) & / & / & 0.749 (0.128) & 0.870 (0.055) & 0.987 (0.001) & 0.994 (0.001) \\
    & 300 & 0.835 (0.099) & 0.917 (0.039) & / & / & 0.752 (0.114) & 0.871 (0.047) & 0.987 (0.001) & 0.994 (0.001) \\
\cmidrule(r){3-10}
{$n$} & {$p$} & \multicolumn{8}{c}{Moderate zero inflation} \\
\hline
100 & 100 & 0.554 (0.148) & 0.760 (0.066) & / & / & 0.463 (0.158) & 0.699 (0.080) & 0.919 (0.028) & 0.959 (0.014) \\
    & 200 & 0.561 (0.116) & 0.761 (0.051) & / & / & 0.502 (0.107) & 0.716 (0.056) & 0.920 (0.024) & 0.960 (0.012) \\
    & 300 & 0.572 (0.117) & 0.767 (0.052) & / & / & 0.493 (0.117) & 0.710 (0.061) & 0.919 (0.021) & 0.959 (0.011) \\
200 & 100 & 0.584 (0.140) & 0.778 (0.062) & 0.010 (0.008) & 0.160 (0.045) & 0.552 (0.114) & 0.751 (0.056) & 0.967 (0.009) & 0.983 (0.005) \\
    & 200 & 0.595 (0.140) & 0.784 (0.061) & / & / & 0.535 (0.141) & 0.742 (0.066) & 0.969 (0.006) & 0.984 (0.003) \\
    & 300 & 0.610 (0.148) & 0.793 (0.060) & / & / & 0.571 (0.064) & 0.758 (0.036) & 0.969 (0.005) & 0.984 (0.002) \\
300 & 100 & 0.589 (0.156) & 0.783 (0.068) & 0.017 (0.013) & 0.228 (0.053) & 0.552 (0.131) & 0.751 (0.068) & 0.979 (0.004) & 0.990 (0.002) \\
    & 200 & 0.611 (0.162) & 0.796 (0.068) & / & / & 0.570 (0.095) & 0.759 (0.052) & 0.979 (0.003) & 0.990 (0.002) \\
    & 300 & 0.629 (0.120) & 0.801 (0.052) & / & / & 0.552 (0.129) & 0.751 (0.062) & 0.980 (0.002) & 0.990 (0.001) \\
\cmidrule(r){3-10}
{$n$} & {$p$} & \multicolumn{8}{c}{Marked zero inflation} \\
\hline
100 & 100 & 0.333 (0.124) & 0.613 (0.067) & / & / & 0.295 (0.119) & 0.561 (0.088) & 0.749 (0.079) & 0.869 (0.043) \\
    & 200 & 0.342 (0.121) & 0.617 (0.055) & / & / & 0.309 (0.095) & 0.566 (0.066) & 0.748 (0.056) & 0.869 (0.031) \\
    & 300 & 0.357 (0.105) & 0.622 (0.050) & / & / & 0.313 (0.084) & 0.567 (0.060) & 0.762 (0.045) & 0.877 (0.024) \\
200 & 100 & 0.356 (0.133) & 0.631 (0.065) & 0.012 (0.010) & 0.153 (0.050) & 0.371 (0.102) & 0.621 (0.062) & 0.914 (0.037) & 0.957 (0.019) \\
    & 200 & 0.379 (0.113) & 0.643 (0.057) & / & / & 0.350 (0.120) & 0.605 (0.076) & 0.911 (0.031) & 0.955 (0.016) \\
    & 300 & 0.401 (0.106) & 0.653 (0.050) & / & / & 0.380 (0.091) & 0.622 (0.059) & 0.920 (0.021) & 0.959 (0.010) \\
300 & 100 & 0.382 (0.123) & 0.647 (0.062) & 0.012 (0.012) & 0.204 (0.057) & 0.383 (0.118) & 0.631 (0.075) & 0.952 (0.035) & 0.976 (0.016) \\
    & 200 & 0.401 (0.121) & 0.657 (0.057) & / & / & 0.392 (0.104) & 0.636 (0.062) & 0.952 (0.017) & 0.976 (0.009) \\
    & 300 & 0.392 (0.114) & 0.650 (0.055) & / & / & 0.389 (0.098) & 0.631 (0.062) & 0.956 (0.015) & 0.978 (0.007) \\
\hline
\end{tabular}
}
\end{table}

\subsection{Evaluation of the prediction performance}\label{simu-pred}

Motivated by Proposition~\ref{pro-suff}, we use the reduction scores $(\mathbf{B}_1,\boldsymbol{\Gamma}_1)^{\top}\boldsymbol{\omega}$ and $(\mathbf{B}_2,\boldsymbol{\Gamma}_2)^{\top}(\boldsymbol{X}-\boldsymbol{\omega})$ for prediction. We compute the scores for both the training and test sets using the parameter estimates obtained from the training set. Following \citet{kelly2021text}, we fit a linear model for the continuous response and a logistic model for the binary response using the training scores. Prediction performance is evaluated on the test set using the mean squared error (MSE) and classification accuracy, respectively.

Table~\ref{tab-unq1-pred-lm} reports the test MSE in Example~\ref{ex-un}. FAHP achieves the smallest prediction error across all configurations. The prediction errors of all methods generally decrease as $n$ and $p$ increase, with a more pronounced improvement as $p$ increases. This pattern is consistent with the ``blessing of dimensionality'' \citep{li2018embracing}. \textcolor{black}{Table~\ref{tab-binq1-pred-logit} reports the test classification accuracy in Example~\ref{ex-bin}. FAHP, HDMR, and FAIR all achieve classification accuracies of at least 0.965, with little difference among them, whereas GFM and gMAVE generally achieve lower accuracies. The differences among FAHP, HDMR, and FAIR arise mainly when $p=100$ and are most pronounced under marked zero inflation. In the three configurations with marked zero inflation and $p=100$, FAHP performs at least as well as HDMR and FAIR.}

\begin{table}[!htbp]
\centering
\caption{Means and standard deviations (in parentheses) of the mean squared error (MSE) on the test set using linear regression in \textbf{Example~\ref{ex-un}}, based on 100 data replications for GFM, gMAVE, FAIR, HDMR, and FAHP.}
\label{tab-unq1-pred-lm}
\resizebox{\textwidth}{!}{
\begin{tabular}{ccccccc}
\hline
&& {GFM} & {gMAVE} & {FAIR} & {HDMR} & {FAHP} \\
\cmidrule(r){3-7}
{$n$} & {$p$} & \multicolumn{5}{c}{Mild zero inflation} \\
\hline
100 & 100 & 0.381 (0.183) & / & 0.474 (0.137) & 0.177 (0.035) & 0.164 (0.027) \\
    & 200 & 0.299 (0.178) & / & 0.411 (0.074) & 0.128 (0.031) & 0.112 (0.018) \\
    & 300 & 0.255 (0.138) & / & 0.387 (0.070) & 0.101 (0.023) & 0.090 (0.014) \\
200 & 100 & 0.346 (0.173) & 0.417 (0.082) & 0.445 (0.075) & 0.155 (0.023) & 0.145 (0.018) \\
    & 200 & 0.270 (0.130) & / & 0.397 (0.058) & 0.103 (0.015) & 0.097 (0.012) \\
    & 300 & 0.230 (0.134) & / & 0.392 (0.045) & 0.085 (0.014) & 0.077 (0.009) \\
300 & 100 & 0.326 (0.151) & 0.287 (0.043) & 0.442 (0.057) & 0.151 (0.018) & 0.143 (0.014) \\
    & 200 & 0.258 (0.128) & / & 0.389 (0.043) & 0.098 (0.017) & 0.092 (0.009) \\
    & 300 & 0.227 (0.130) & / & 0.385 (0.039) & 0.084 (0.014) & 0.076 (0.008) \\
\cmidrule(r){3-7}
{$n$} & {$p$} & \multicolumn{5}{c}{Moderate zero inflation} \\
\hline
100 & 100 & 0.375 (0.213) & / & 0.518 (0.125) & 0.157 (0.033) & 0.144 (0.024) \\
    & 200 & 0.350 (0.225) & / & 0.430 (0.076) & 0.106 (0.034) & 0.090 (0.014) \\
    & 300 & 0.293 (0.182) & / & 0.411 (0.081) & 0.081 (0.022) & 0.070 (0.012) \\
200 & 100 & 0.369 (0.203) & 0.387 (0.078) & 0.479 (0.092) & 0.142 (0.021) & 0.132 (0.017) \\
    & 200 & 0.297 (0.168) & / & 0.411 (0.061) & 0.084 (0.015) & 0.076 (0.010) \\
    & 300 & 0.263 (0.163) & / & 0.401 (0.049) & 0.064 (0.013) & 0.057 (0.007) \\
300 & 100 & 0.358 (0.187) & 0.257 (0.041) & 0.476 (0.060) & 0.137 (0.020) & 0.128 (0.015) \\
    & 200 & 0.269 (0.152) & / & 0.407 (0.047) & 0.080 (0.015) & 0.073 (0.007) \\
    & 300 & 0.262 (0.170) & / & 0.391 (0.040) & 0.061 (0.014) & 0.053 (0.005) \\
\cmidrule(r){3-7}
{$n$} & {$p$} & \multicolumn{5}{c}{Marked zero inflation} \\
\hline
100 & 100 & 0.508 (0.294) & / & 0.589 (0.185) & 0.213 (0.042) & 0.205 (0.040) \\
    & 200 & 0.461 (0.246) & / & 0.488 (0.089) & 0.154 (0.039) & 0.137 (0.022) \\
    & 300 & 0.412 (0.229) & / & 0.451 (0.080) & 0.121 (0.031) & 0.109 (0.020) \\
200 & 100 & 0.474 (0.233) & 0.533 (0.110) & 0.550 (0.095) & 0.192 (0.027) & 0.183 (0.021) \\
    & 200 & 0.410 (0.223) & / & 0.468 (0.083) & 0.126 (0.019) & 0.118 (0.015) \\
    & 300 & 0.358 (0.196) & / & 0.438 (0.057) & 0.101 (0.013) & 0.095 (0.010) \\
300 & 100 & 0.463 (0.227) & 0.373 (0.059) & 0.534 (0.068) & 0.183 (0.025) & 0.176 (0.022) \\
    & 200 & 0.375 (0.220) & / & 0.457 (0.054) & 0.122 (0.017) & 0.114 (0.012) \\
    & 300 & 0.382 (0.213) & / & 0.429 (0.047) & 0.098 (0.015) & 0.089 (0.008) \\
\hline
\end{tabular}}
\end{table}

\begin{table}[p]
\centering
\caption{Means and standard deviations (in parentheses) of classification accuracy on the test set using logistic regression in \textbf{Example~\ref{ex-bin}}, based on 100 data replications for GFM, gMAVE, FAIR, HDMR, and FAHP.}
\label{tab-binq1-pred-logit}
\resizebox{\textwidth}{!}{
\begin{tabular}{ccccccc}
\hline
&& {GFM} & {gMAVE} & {FAIR} & {HDMR} & {FAHP} \\
\cmidrule(r){3-7}
{$n$} & {$p$} & \multicolumn{5}{c}{Mild zero inflation} \\
\hline
100 & 100 & 0.911 (0.082) & / & 0.994 (0.009) & 0.995 (0.010) & 0.997 (0.006) \\
    & 200 & 0.908 (0.092) & / & 0.999 (0.003) & 0.999 (0.003) & 0.999 (0.003) \\
    & 300 & 0.911 (0.091) & / & 1.000 (0.000) & 0.999 (0.002) & 1.000 (0.001) \\
200 & 100 & 0.897 (0.094) & 0.920 (0.033) & 0.997 (0.006) & 0.999 (0.002) & 0.999 (0.002) \\
    & 200 & 0.912 (0.101) & / & 1.000 (0.001) & 1.000 (0.001) & 1.000 (0.001) \\
    & 300 & 0.928 (0.092) & / & 1.000 (0.000) & 1.000 (0.000) & 1.000 (0.001) \\
300 & 100 & 0.898 (0.100) & 0.968 (0.018) & 0.997 (0.004) & 1.000 (0.001) & 0.999 (0.002) \\
    & 200 & 0.930 (0.077) & / & 1.000 (0.001) & 1.000 (0.000) & 1.000 (0.000) \\
    & 300 & 0.914 (0.097) & / & 1.000 (0.000) & 1.000 (0.000) & 1.000 (0.000) \\
\cmidrule(r){3-7}
{$n$} & {$p$} & \multicolumn{5}{c}{Moderate zero inflation} \\
\hline
100 & 100 & 0.885 (0.099) & / & 0.986 (0.016) & 0.995 (0.009) & 0.995 (0.008) \\
    & 200 & 0.884 (0.106) & / & 0.998 (0.005) & 1.000 (0.001) & 1.000 (0.003) \\
    & 300 & 0.893 (0.100) & / & 1.000 (0.002) & 1.000 (0.002) & 1.000 (0.000) \\
200 & 100 & 0.872 (0.108) & 0.923 (0.028) & 0.992 (0.008) & 0.998 (0.005) & 0.998 (0.004) \\
    & 200 & 0.874 (0.110) & / & 0.999 (0.003) & 1.000 (0.001) & 1.000 (0.001) \\
    & 300 & 0.890 (0.102) & / & 1.000 (0.001) & 1.000 (0.001) & 1.000 (0.000) \\
300 & 100 & 0.872 (0.112) & 0.970 (0.015) & 0.992 (0.006) & 0.998 (0.003) & 0.999 (0.002) \\
    & 200 & 0.891 (0.107) & / & 0.999 (0.001) & 1.000 (0.001) & 1.000 (0.001) \\
    & 300 & 0.856 (0.112) & / & 1.000 (0.001) & 1.000 (0.000) & 1.000 (0.000) \\
\cmidrule(r){3-7}
{$n$} & {$p$} & \multicolumn{5}{c}{Marked zero inflation} \\
\hline
100 & 100 & 0.836 (0.107) & / & 0.965 (0.025) & 0.979 (0.019) & 0.985 (0.014) \\
    & 200 & 0.838 (0.118) & / & 0.992 (0.011) & 0.994 (0.010) & 0.997 (0.005) \\
    & 300 & 0.840 (0.116) & / & 0.997 (0.008) & 0.997 (0.006) & 0.998 (0.004) \\
200 & 100 & 0.826 (0.109) & 0.890 (0.033) & 0.979 (0.013) & 0.992 (0.007) & 0.993 (0.007) \\
    & 200 & 0.823 (0.124) & / & 0.996 (0.004) & 0.998 (0.004) & 0.999 (0.003) \\
    & 300 & 0.849 (0.117) & / & 0.999 (0.002) & 1.000 (0.002) & 1.000 (0.002) \\
300 & 100 & 0.839 (0.111) & 0.942 (0.021) & 0.979 (0.011) & 0.993 (0.006) & 0.993 (0.006) \\
    & 200 & 0.835 (0.111) & / & 0.996 (0.005) & 1.000 (0.001) & 0.999 (0.002) \\
    & 300 & 0.799 (0.123) & / & 0.999 (0.002) & 1.000 (0.001) & 1.000 (0.001) \\
\hline
\end{tabular}}
\end{table}

To further assess the sufficiency of the estimated reduction scores, we apply the conditional distance covariance test \citep{wang2015conditional} to the test set to examine whether the response and the count vector are conditionally independent given the estimated scores. Table~\ref{tab-unq1-cit} reports the means and standard deviations of the resulting $p$-values in Example~\ref{ex-un}. FAHP consistently yields substantially larger mean $p$-values than the competing methods. The mean $p$-values of FAIR and HDMR are at most 0.05 in most configurations, whereas those of GFM and gMAVE lie between those of FAHP and FAIR or HDMR.

\begin{table}[!htb]
\centering
\caption{Means and standard deviations (in parentheses) of the $p$-values from conditional independence tests on the test set in \textbf{Example~\ref{ex-un}}, based on 100 data replications for GFM, gMAVE, FAIR, HDMR, and FAHP.}
\label{tab-unq1-cit}
\renewcommand{\arraystretch}{0.89}
\resizebox{\textwidth}{!}{
\begin{tabular}{ccccccc}
\hline
&& {GFM} & {gMAVE} & {FAIR} & {HDMR} & {FAHP} \\
\cmidrule(r){3-7}
{$n$} & {$p$} & \multicolumn{5}{c}{Mild zero inflation} \\
\hline
100 & 100 & 0.473 (0.253) & / & 0.010 (0.000) & 0.012 (0.006) & 0.800 (0.112) \\
    & 200 & 0.525 (0.265) & / & 0.010 (0.000) & 0.010 (0.000) & 0.885 (0.094) \\
    & 300 & 0.588 (0.259) & / & 0.010 (0.000) & 0.010 (0.000) & 0.907 (0.109) \\
200 & 100 & 0.517 (0.317) & 0.191 (0.144) & 0.010 (0.000) & 0.010 (0.003) & 0.915 (0.090) \\
    & 200 & 0.708 (0.271) & / & 0.010 (0.000) & 0.010 (0.000) & 0.974 (0.037) \\
    & 300 & 0.760 (0.262) & / & 0.010 (0.000) & 0.010 (0.000) & 0.982 (0.033) \\
300 & 100 & 0.518 (0.349) & 0.288 (0.175) & 0.010 (0.000) & 0.010 (0.000) & 0.947 (0.082) \\
    & 200 & 0.718 (0.302) & / & 0.010 (0.000) & 0.010 (0.000) & 0.992 (0.015) \\
    & 300 & 0.759 (0.306) & / & 0.010 (0.000) & 0.010 (0.000) & 0.993 (0.031) \\
\cmidrule(r){3-7}
{$n$} & {$p$} & \multicolumn{5}{c}{Moderate zero inflation} \\
\hline
100 & 100 & 0.449 (0.254) & / & 0.010 (0.000) & 0.029 (0.051) & 0.832 (0.108) \\
    & 200 & 0.492 (0.284) & / & 0.010 (0.000) & 0.010 (0.000) & 0.892 (0.108) \\
    & 300 & 0.570 (0.279) & / & 0.010 (0.000) & 0.010 (0.000) & 0.939 (0.066) \\
200 & 100 & 0.500 (0.329) & 0.259 (0.160) & 0.010 (0.000) & 0.015 (0.016) & 0.943 (0.079) \\
    & 200 & 0.642 (0.277) & / & 0.010 (0.000) & 0.010 (0.001) & 0.985 (0.030) \\
    & 300 & 0.732 (0.308) & / & 0.010 (0.000) & 0.010 (0.000) & 0.996 (0.009) \\
300 & 100 & 0.504 (0.358) & 0.326 (0.198) & 0.010 (0.000) & 0.024 (0.057) & 0.970 (0.050) \\
    & 200 & 0.690 (0.346) & / & 0.010 (0.000) & 0.010 (0.000) & 0.997 (0.008) \\
    & 300 & 0.702 (0.360) & / & 0.010 (0.000) & 0.010 (0.000) & 0.996 (0.026) \\
\cmidrule(r){3-7}
{$n$} & {$p$} & \multicolumn{5}{c}{Marked zero inflation} \\
\hline
100 & 100 & 0.425 (0.259) & / & 0.010 (0.000) & 0.116 (0.171) & 0.774 (0.135) \\
    & 200 & 0.471 (0.305) & / & 0.010 (0.000) & 0.014 (0.020) & 0.859 (0.128) \\
    & 300 & 0.483 (0.295) & / & 0.010 (0.000) & 0.010 (0.004) & 0.891 (0.137) \\
200 & 100 & 0.428 (0.306) & 0.235 (0.165) & 0.010 (0.000) & 0.120 (0.167) & 0.877 (0.115) \\
    & 200 & 0.521 (0.351) & / & 0.010 (0.000) & 0.011 (0.006) & 0.962 (0.055) \\
    & 300 & 0.602 (0.350) & / & 0.010 (0.000) & 0.010 (0.000) & 0.974 (0.054) \\
300 & 100 & 0.417 (0.362) & 0.300 (0.179) & 0.010 (0.000) & 0.098 (0.142) & 0.925 (0.096) \\
    & 200 & 0.539 (0.404) & / & 0.010 (0.000) & 0.011 (0.005) & 0.985 (0.030) \\
    & 300 & 0.507 (0.420) & / & 0.010 (0.000) & 0.010 (0.000) & 0.994 (0.021) \\
\hline
\end{tabular}}
\end{table}

\FloatBarrier

\subsection{Determining the number of factors}\label{simu-facnum}

\looseness=-1 \textcolor{black}{We evaluate IC$_1$ and IC$_2$ in Example~3, where the true number of factors is $q^*=2$ and the candidate set is $\mathcal{Q}=\{1,2,3,4,5\}$.} Table~\ref{tab-factor-number} reports the numbers of replications in which each criterion underestimates or overestimates the true number of factors out of 100 replications.

\begin{table}[!htb]
\centering
\caption{Counts of underestimation and overestimation of the true number of factors ($q^*=2$) for IC$_1$ and IC$_2$ at three levels of zero inflation, based on 100 data replications.}
\label{tab-factor-number}
\small
\setlength{\tabcolsep}{9pt}
\renewcommand{\arraystretch}{1.0}
\begin{tabular}{@{}cc*{6}{c}@{}}
\hline
 & & \multicolumn{3}{c}{IC$_1$} & \multicolumn{3}{c}{IC$_2$} \\
\cmidrule(lr){3-5}\cmidrule(lr){6-8}
$n$ & $p$ & Mild & Moderate & Marked & Mild & Moderate & Marked \\
\midrule
\multicolumn{8}{c}{Underestimation} \\
\multirow{3}{*}{100} & 100 & 0 & 0 & 31 & 0 & 2 & 53 \\
 & 200 & 0 & 0 & 1 & 0 & 0 & 4 \\
 & 300 & 0 & 0 & 1 & 0 & 0 & 3 \\
\addlinespace[1pt]
\multirow{3}{*}{200} & 100 & 0 & 0 & 6 & 0 & 0 & 6 \\
 & 200 & 0 & 0 & 0 & 0 & 0 & 0 \\
 & 300 & 0 & 0 & 0 & 0 & 0 & 0 \\
\addlinespace[1pt]
\multirow{3}{*}{300} & 100 & 0 & 0 & 5 & 0 & 0 & 5 \\
 & 200 & 0 & 0 & 0 & 0 & 0 & 0 \\
 & 300 & 0 & 0 & 0 & 0 & 0 & 0 \\
\midrule
\multicolumn{8}{c}{Overestimation} \\
\multirow{3}{*}{100} & 100 & 0 & 1 & 0 & 0 & 0 & 0 \\
 & 200 & 0 & 0 & 0 & 0 & 0 & 0 \\
 & 300 & 0 & 0 & 0 & 0 & 0 & 0 \\
\addlinespace[1pt]
\multirow{3}{*}{200} & 100 & 0 & 0 & 0 & 0 & 0 & 0 \\
 & 200 & 0 & 0 & 0 & 0 & 0 & 0 \\
 & 300 & 0 & 0 & 1 & 0 & 0 & 1 \\
\addlinespace[1pt]
\multirow{3}{*}{300} & 100 & 1 & 0 & 0 & 1 & 0 & 0 \\
 & 200 & 0 & 0 & 0 & 0 & 0 & 0 \\
 & 300 & 0 & 0 & 0 & 0 & 0 & 0 \\
\hline
\end{tabular}
\end{table}

Under mild and moderate zero inflation, both criteria correctly select the true number of factors in almost all replications for all configurations of $(n,p)$. Under marked zero inflation, both criteria tend to underestimate the number of factors when $n$ and $p$ are small, but the frequency of underestimation decreases rapidly as $n$ and $p$ increase. These results are consistent with the model selection consistency established in Theorem~\ref{thm-facnum} and support the use of both criteria.

\nocite{lee2013poisson,li2018embracing,xia2002adaptive}

\FloatBarrier
\newpage

\section{Real data analyses}\label{real}

In this section, we apply FAHP and the competing methods to microbiome and news text datasets.

\subsection{Root-associated microbiome data}\label{real-root}

Root microbiomes contribute to plant health and growth by enhancing nutrient uptake, increasing resistance to diseases, and improving soil structure. \citet{edwards2018compositional} studied the root microbiomes of rice plants throughout the plant life cycle. The study covered 1510 samples from the rhizosphere, rhizoplane, and endosphere, collected over three growing seasons at two field sites in the United States. The V4 region of the 16S rRNA gene was sequenced, and operational taxonomic units (OTUs) appearing in less than $5\%$ of the samples were filtered out, leaving 10893 OTUs. \citet{edwards2018compositional} found that the composition of the root microbiome changes with the age of the plant.

We revisited the regression of rice plant age on microbial OTU counts and compared FAHP with the competing methods on a subset of these data. We used the 226 rhizosphere samples from plants grown at the California field site in 2014 and 2015 and restricted the analysis to 85 phylogenetically diverse OTUs that are informative about plant age. For further details, see \citet{edwards2018compositional} and \citet{pang2023factor}. The count vector of a sample consisted of the counts of the 85 OTUs. We set $\boldsymbol{s}_{y_i}=y_i$, so that $d=1$.

We randomly divided the samples into a training set (70\%) and a test set (30\%), which gave 158 training and 68 test samples. We fitted FAHP to the training set with $q=1,\ldots,5$ factors and computed the scores of both the training and test samples using the parameter estimates obtained from the training set. For each $q$, a linear model (LM) and a generalized additive model (GAM) with a smooth term for each score were fitted using plant age as the response and the training scores as predictors. The fitted models were then used to predict the ages of the test samples from their scores. The same procedure was applied to GFM and FAIR at the same $q$ and to HDMR and multinomial inverse regression (MNIR) \citep{taddy2013multinomial}, which have no latent factors and therefore do not depend on $q$. We did not include gMAVE because the training set had 158 samples, fewer than $2p$.

Table~\ref{tab-root} reports the test MSE. FAHP, GFM, and HDMR achieved smaller prediction errors than FAIR and MNIR for every $q$ and both prediction models. FAHP and GFM performed comparably across the settings, with FAHP yielding a lower MSE in eight of the ten comparisons. Overall, FAHP achieved the lowest MSE in most of the settings considered.

\begin{table}[!htbp]
\centering
\caption{Prediction MSE on the test set of the root-associated microbiome data using a linear model (LM) and a generalized additive model (GAM) for GFM, FAIR, MNIR, HDMR, and FAHP. HDMR and MNIR have no factors, so their errors do not depend on $q$.}
\label{tab-root}
\begin{tabular}{ccccccc}
\hline
& & {GFM} & {FAIR} & {MNIR} & {HDMR} & {FAHP} \\
\cmidrule(r){1-7}
\multirow{5}{*}{LM} & $q=1$ & 231.6 & 693.0 & \multirow{5}{*}{651.8} & \multirow{5}{*}{239.4} & 222.1 \\
& $q=2$ & 193.4 & 760.7 & & & 173.5 \\
& $q=3$ & 171.9 & 892.5 & & & 171.8 \\
& $q=4$ & 172.7 & 1243.7 & & & 181.5 \\
& $q=5$ & 167.8 & 761.0 & & & 161.4 \\
\hline
\multirow{5}{*}{GAM} & $q=1$ & 180.3 & 215.3 & \multirow{5}{*}{297.7} & \multirow{5}{*}{172.2} & 176.5 \\
& $q=2$ & 141.5 & 462.0 & & & 131.6 \\
& $q=3$ & 102.2 & 487.5 & & & 106.2 \\
& $q=4$ & 115.8 & 1323.0 & & & 103.9 \\
& $q=5$ & 169.4 & 350.5 & & & 153.5 \\
\hline
\end{tabular}
\end{table}

\subsection{Fake news data}

In an era where information spreads rapidly via online platforms, the ability to discern true from false information is increasingly vital. Fake news, which is defined as deliberately fabricated information presented as genuine news, poses serious threats to public judgment and the credibility of governments. Its broad impact on public opinion, political discourse, and social dynamics highlights the critical need for effective detection and countermeasures \citep{lazer2018science, scheufele2019science, kim2021systematic}.

We downloaded the fake news dataset from \url{https://www.kaggle.com/datasets/navinbondade23/fake-and-real-news-clean-dataset-with-eda-data}, which contains 33285 news articles collected and cleaned from May 2015 to December 2017. We used the 919 articles published in December 2016, of which 425 are real news and 494 are fake news. We coded fake news as $y_i=1$ and real news as $y_i=-1$ and set $\boldsymbol{s}_{y_i}=y_i$. We converted each article to lower case, removed punctuation, numbers, and stop words, stemmed the remaining words, and constructed a term frequency matrix, whose $(i,j)$th entry is the number of times word $j$ appears in article $i$.

We kept the $K$ most frequent words for $K=100$, 300, 500, 800, 1000, 1500, and 2000. The proportion of zero counts increased with $K$ from $74\%$ at $K=100$ to $95\%$ at $K=2000$. We randomly divided the articles into a training set (70\%) and a test set (30\%), which gave 643 training and 276 test articles. For the training set with $K=500$, both IC$_1$ and IC$_2$ selected one factor, and we used $q=1$ for all $K$. We fitted FAHP to the training set and computed the scores of the training and test articles. A logistic regression model was fitted to the labels using the training scores, and a test article was classified as fake news if its predicted probability exceeded 0.5. The same procedure was applied to GFM, HDMR, and MNIR. We did not include FAIR and gMAVE because of their computational cost at these vocabulary sizes. We evaluated the classifiers by their accuracy and the area under the ROC curve (AUC) on the test set.

\begin{table}[!htb]
\centering
\caption{Classification accuracy and area under the ROC curve (AUC) on the test set of the fake news data using logistic regression for MNIR, HDMR, GFM, and FAHP at vocabulary sizes $K$ from 100 to 2000.}
\label{tab-fake}
\renewcommand{\arraystretch}{0.86}
\begin{tabular}{ccccccccc}
\hline
 & \multicolumn{2}{c}{MNIR} & \multicolumn{2}{c}{HDMR} & \multicolumn{2}{c}{GFM} & \multicolumn{2}{c}{FAHP} \\
\cmidrule(r){2-3} \cmidrule(r){4-5} \cmidrule(r){6-7} \cmidrule(r){8-9}
$K$ & Accuracy & AUC & Accuracy & AUC & Accuracy & AUC & Accuracy & AUC \\
\cmidrule(r){1-9}
100  & 0.949 & 0.970 & 0.967 & 0.963 & 0.949 & 0.989 & 0.996 & 1.000 \\
300  & 0.949 & 0.981 & 0.982 & 0.999 & 0.957 & 0.993 & 0.993 & 0.996 \\
500  & 0.946 & 0.984 & 0.993 & 1.000 & 0.949 & 0.992 & 0.993 & 1.000 \\
800  & 0.938 & 0.976 & 0.971 & 0.995 & 0.953 & 0.991 & 0.986 & 0.999 \\
1000 & 0.938 & 0.975 & 0.957 & 0.994 & 0.913 & 0.974 & 0.975 & 0.976 \\
1500 & 0.924 & 0.972 & 0.935 & 0.979 & 0.841 & 0.918 & 0.971 & 0.985 \\
2000 & 0.931 & 0.977 & 0.906 & 0.928 & 0.797 & 0.882 & 0.964 & 0.985 \\
\hline
\end{tabular}
\end{table}

\FloatBarrier
Table~\ref{tab-fake} reports the test accuracy and AUC. FAHP achieved the highest or tied for the highest accuracy at \textcolor{black}{all vocabulary sizes}. Its accuracy ranged from 0.964 to 0.996, and its AUC ranged from 0.976 to 1.000. As $K$ increased from 500 to 2000, accuracy declined more for GFM and HDMR than for FAHP and MNIR. The limited gains from larger vocabularies suggest that the most frequent words already captured much of the predictive information in these data.

\section{Discussion}\label{sec-dis}

High-dimensional sparse count data pose substantial challenges for dimension reduction and prediction. Existing factor models for zero-inflated count data often impose restrictive assumptions on the zero-inflation mechanism and typically do not incorporate response information. Existing model-based inverse regression methods, on the other hand, do not explicitly account for excess zeros and residual dependencies among count variables simultaneously. In this paper, we propose a factor-augmented hurdle Poisson (FAHP) model that integrates factor modeling and inverse regression within a unified framework for sufficient dimension reduction.

The FAHP model links the binary and positive count components through shared latent factors without imposing a restrictive functional relationship between them. The inverse regression structure allows us to identify sufficient reduction directions associated with both the latent factors and the response. We develop a projected alternating maximization algorithm for parameter estimation and establish finite-sample error bounds for the estimators of the natural parameter matrices, with minimax-optimal convergence rates when the number of factors is correctly specified and both the factor number and the response-basis dimension are fixed. We also propose an information criterion for selecting the number of factors and establish its model selection consistency. \textcolor{black}{Extensive simulation studies and real data analyses demonstrate the effectiveness of FAHP in subspace estimation, prediction, and selection of the number of factors.}

Several directions merit further investigation. First, although FAHP is developed for count data, its modeling framework could be extended to semicontinuous data, mixed-type data, and multimodal data. Second, it would be interesting to investigate the theoretical properties of FAHP when the number of factors diverges \citep{gu2023joint}. Third, feature selection is important for enhancing interpretability in biological and text data analyses \citep{kelly2021text, pang2023factor}. Incorporating regularization penalties into the objective function for variable selection and establishing the corresponding theoretical guarantees would be another promising direction.

\bibliographystyle{chicago}
\bibliography{name}

\end{document}